\documentclass[ reprint,
superscriptaddress,
 amsmath,amssymb,
 aps,
pra,
]{revtex4-2}

\usepackage{graphicx}
\usepackage{dcolumn}
\usepackage{bm}
\usepackage{siunitx} 
\usepackage{xcolor}

\begin{document}

\preprint{APS/123-QED}

\title{Gravimetry from a moving platform using a strapdown cold-atom interferometer}

\author{Yannick Bidel}
\author{Alexandre Mainos}
\author{Sarah Darmon}%
\author{Cédric Blanchard}
\author{Nassim Zahzam}
\author{Alexandre Bresson}
\author{Alexis Bonnin}
\author{Sylvain Schwartz}
\affiliation{DPHY, ONERA, Universit\'e Paris Saclay, 91123 Palaiseau, France}

\author{Malo Cadoret}
\altaffiliation[Present Address: ]{Q-CTRL UK Ltd, Oxford Centre for Innovation, Blue Boar Court, 9, Alfred Street, 
OXFORD OX1 4EH, United Kingdom}
\affiliation{LCM, CNAM, 93210 La Plaine Saint-Denis, France}

\author{Benoit Kaczmarczuk}
\author{Quentin Beaufils}
\author{Franck Pereira dos Santos}
\affiliation{Laboratoire Temps Espace, Observatoire de Paris, Universit\'e PSL, Sorbonne Universit\'e, Universit\'e de Lille, LNE, CNRS, 61 avenue de l’Observatoire, 75014 Paris, France}

\author{Laura Faure}
\author{Cédric Majek}
\author{Thibaut Dufour}
\affiliation{Exail, 27 avenue de la Poterie, 33170 Gradignan, France}

\author{Fagher Wahab}
\affiliation{SENER Aeroespacial, Spain}

\author{Tim Enzlberger Jensen}
\affiliation{Department of Space Research and Space Technology, Technical University of Denmark, Kgs. Lyngby, Denmark}


\date{\today}

\begin{abstract}

Atom interferometry is a promising technology for marine and airborne gravimetry, as it requires no calibration and is inherently drift-free. However, its implementation typically relies on a bulky gyro-stabilized platform to maintain the instrument's alignment with the gravity vector despite carrier motion. Here, we present an onboard cold-atom gravimeter capable of operating without such a platform, thereby significantly reducing its size, weight, and power consumption. The instrument is based on the hybridization of a cold-atom interferometer with classical accelerometers and gyroscopes. Using a hexapod to reproduce simulated carrier motions, we performed gravity measurements with root-mean-square (RMS) errors of 0.14 mGal under airborne motion conditions and 0.33 mGal under marine motion conditions. Compared with a gyro-stabilized atom gravimeter operating under the same conditions, our instrument achieves comparable precision under marine motion and a twofold improvement under airborne motion. This work paves the way for the development of miniaturized onboard cold-atom inertial sensors for geodesy, geophysics, and navigation.

\end{abstract}


\maketitle


\section{Introduction}

Precise knowledge of Earth's gravity field is essential across various fields. In geodesy, it enables the precise definition of a reference surface for heights \cite{Torge2012}. In geophysics, gravity anomalies and their temporal variations provide information on the mass distribution and its variations \cite{Vancamp2017}, and can be used to study volcanoes \cite{Antoni2022}, earthquakes \cite{Tang2023}, ice melting \cite{Velicogna2006}, or resource exploration. Autonomous navigation, namely without GNSS, also requires a precise gravity field map \cite{Groves2013}. Atom interferometry has revolutionized gravimetry by providing robust instruments capable of delivering absolute measurements (no calibration required, free from drift) with a high sensitivity.

For land gravimetry, atom interferometry gravimeters match or surpass the best gravimeters based on classical technology \cite{Freier2016, Merlet2021, Xu2022, Wang2018, Li2023} and have started to be deployed in the field \cite{Wu2019, Antoni2022, Shettell2024}. For airborne and marine gravimetry, atom interferometry is the most mature technology for absolute measurements, with accuracy surpassing previous studies \cite{Baumann2012}. Since the first demonstration of marine gravimetry in 2015 \cite{Bidel2018} and of airborne gravimetry in 2017 \cite{Bidel2020}, many campaigns have been reported \cite{Bidel2023, Zhou2024, Jensen2025, Zhou2025, Che2025, Wang2026, Li2026, Everitt2026}, achieving a precision of around~1~mGal (1~mGal = \num{1E-5}~\unit{\meter\per\second\squared}), comparable to or better than gravimeters based on classical technology \cite{Bidel2023, Zhou2025}. The long-term stability of the technology has also been demonstrated during a 71-day continuous marine survey \cite{Zhou2025}. However, onboard cold-atom gravimeters require a large gyro-stabilized platform to maintain the sensor aligned with gravity, thereby preventing their use on compact platforms such as small airplanes or drones \cite{Dale2026}. Without this platform, rotations induce additional phase shifts and contrast loss in the atom interferometer, precluding its use for onboard applications. Tip-tilt mirrors have been used to counteract rotation-induced contrast loss, but additional phase shifts remain \cite{Lan2012, Beaufils2023, Darmagnac2024, Marquet2026}. No onboard gravity measurements have been reported using this technology. Strapdown gravimetry has been reported recently onboard a ship, but the method used to cope with rotations has not been described in detail \cite{Everitt2026}.

Here, we report gravity measurements from a moving platform with a strapdown atom interferometer, in which the contrast losses and additional phases have been mitigated by hybridizing the atom interferometer with classical accelerometers and gyroscopes. Despite the absence of a gyro-stabilized platform, we demonstrate high-performance gravity measurements. In a static configuration, we achieved gravity measurements at tilt angles up to 17\unit{\degree}, with errors consistently below 1.3 mGal. In a dynamic configuration on a motion simulator, we obtained gravity measurements with RMS errors of 0.14 mGal for airborne motion and 0.33 mGal for marine motion. Compared with a gyro-stabilized atom gravimeter under the same conditions \cite{Bidel2020}, the achieved precision is the same for marine motion and a factor of two better for airborne motion.

This article is organized as follows. In the first part, a description of the atom interferometer is provided. Then, we describe the hybridization method used to determine the acceleration from the measurements of the atom interferometer and the classical accelerometers and gyroscopes. Next, we present the method used to derive gravity from the accelerations and attitudes of the sensor. Finally, we present static tests and dynamic tests with a hexapod simulating airborne and marine motions.

\section{Gravimeter description}

\begin{figure}[h]
\includegraphics[width=0.48\textwidth]{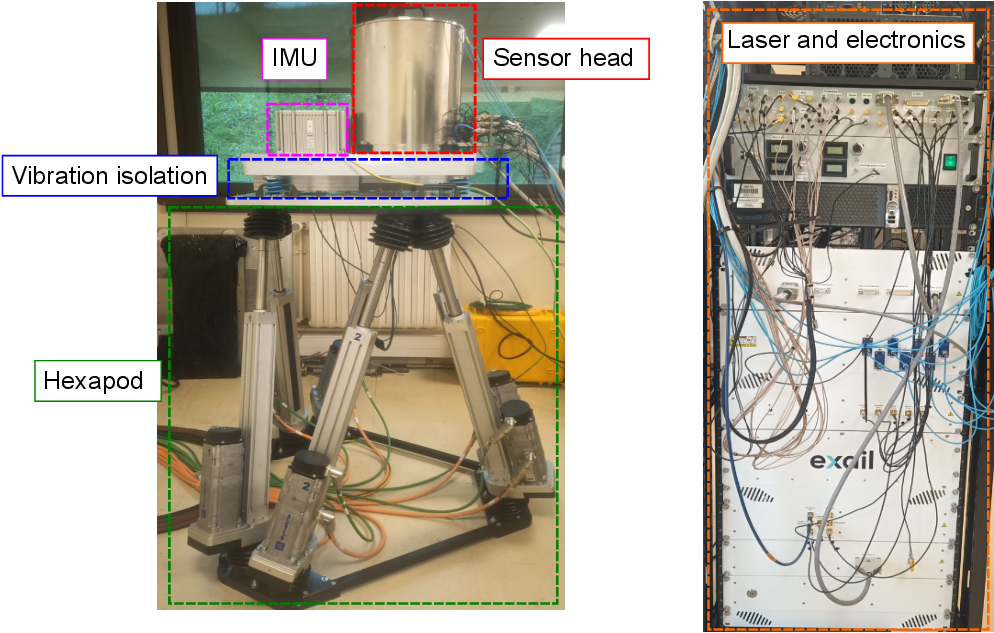}
\caption{\label{fig_Gravimeter}Left: Cold-atom gravimeter mounted on a motion simulator. Right: Laser and electronics system for the operation of the gravimeter.}
\end{figure}

The cold atom gravimeter is composed of a sensor head where the acceleration is measured with atom interferometry, an Inertial Measurement Unit (IMU) for orientation measurements, as well as electronic and laser systems (see Fig. \ref{fig_Gravimeter}). The sensor head consists of a vacuum chamber where cold rubidium atoms are produced and interrogated, magnetic coils, optics for shaping the laser beams and collecting atomic fluorescence and two layers of mu-metal for shielding against external magnetic fields. For hybridization, we use three force-balanced accelerometers and three fiber-optic gyroscopes that are located in the sensor head. The laser system generates laser beams at 780 nm used to cool, manipulate, and detect atoms. It is based on a frequency-doubled fiber bench at 1560 nm \cite{Lienhart2007}. The repumper and the Raman laser are generated by phase modulation \cite{Carraz2009, Carraz2012}. The power control (acousto-optic modulators and shutters) and the beam splitting are performed on a micro optical bench. The IMU is a navigation-grade IMU from iMAR Navigation \cite{Jensen2024}. It measures the orientation of the sensor to an accuracy better than $0.01^\circ$. The sensor head and the IMU can be mounted on a vibration isolation platform that uses a four-point flexible support architecture arranged in a quadrangular configuration, with a natural frequency of 6.5 Hz along the vertical axis. The sensor head has a volume of 27 L (Ø=31 cm, h=36 cm) and a mass of 48 kg. This represents a considerable reduction in size and mass compared with a gyro-stabilized sensor head (486 L, 200 kg) \cite{Bidel2018}.

\begin{figure}[h]
\includegraphics[width=0.48\textwidth]{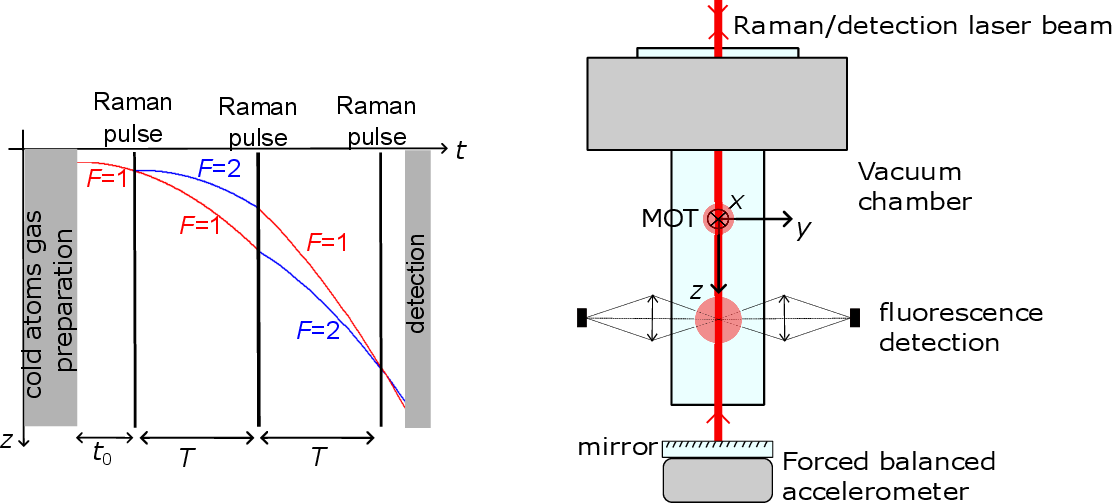}
\caption{\label{fig_principle} Principle of the cold atom accelerometer. Left: atom interferometer description. Right : scheme of the atom laser interaction area.}
\end{figure}

The principle of the atom accelerometer is based on measuring the acceleration of a test mass in free fall. The test mass is a cold gas of atoms (rubidium-87). It is produced from a magneto-optical trap (MOT) loaded from a background vapor. After a stage of optical molasses and a state selection via microwaves, a cloud of typically one million atoms is obtained in the magnetic-field-insensitive ground state ($F=1, m_F=0$) and at a temperature of 1.5 $\mu K$. The acceleration of the free-falling cloud of cold atoms is then measured by light-pulse atom interferometry. After $t_0=8.6$ ms of free fall, three Raman laser pulses equally spaced by $T$ = 10 or 20 ms couple the two hyperfine ground states $F=1, m_F=0$ and $F=2, m_F=0$. The pulses have the same power and their durations are respectively equal to 10, 14, and 10 $\mu$s. In this interferometry sequence, the first pulse acts as a matter-wave beam splitter, the second acts as a mirror, and the last one recombines the matter waves (see Fig. \ref{fig_principle}). The phase shift at the output of the interferometer is equal to:
\begin{equation}
\varphi=\left(\mathbf{k}_{\mathrm{eff}} \cdot \mathbf{a}_{at} -\alpha \right) T^2
\end{equation}
where $\mathbf{k_{\mathrm{eff}}}$ is the effective Raman wave vector, $\mathbf{a}_{at}$ is the acceleration of the free-falling atoms relative to the mirror that retro-reflects the Raman laser, and $\alpha$ is the rate of the radio-frequency chirp applied to the Raman frequency, which is chosen to keep the Raman transition resonant despite the increasing Doppler shift due to the atom acceleration. The sign of $\alpha$ and thus the direction of $\mathbf{k_{\mathrm{eff}}}$ are changed at each cycle in order to eliminate some systematic effects. A random component is also added to the chirp to ensure that the phase of the atom interferometer is randomly distributed under all conditions.

The population of atoms in the two hyperfine states corresponding to the two output ports of the interferometer is then measured using a fluorescence method. The proportion $P$ of atoms in the upper state after the interferometer sequence can be written as:
\begin{equation}\label{Eq_OutputAI}
P=P_m-\frac{C}{2}\cos (\varphi)
\end{equation}
where $P_m$ is the offset of the fringe and $C$ is the contrast. For our setup, in static conditions without rotation, we obtain $P_m=0.45$ and $C= 0.38$. The repetition period of this cycle is equal to 100 ms.

In order to extract the phase of the atom interferometer from the proportion of atoms $P$ and resolve the cosine function ambiguity, we use classical accelerometers and gyroscopes to estimate the acceleration of the free-falling atoms and thus the phase of the interferometer. The contrast reduction caused by rotation is also estimated using these sensors. Then, we estimate the errors in the classical accelerometer (bias, scale factor error, alignment error) by minimizing the difference between the measured phase of the atom interferometer and the phase estimated from the classical inertial sensors. The hybrid atom accelerometer output is then given by the classical accelerometer measurement, corrected for its errors using the atom interferometer. Details about this hybridization are given in section \ref{part_hybrid}.

Three-axis acceleration measurements are needed to derive gravity for a strapdown gravimeter. To this end, we combine the vertical atom accelerometer with two orthogonal horizontal classical accelerometers. We then use the orientation of the sensor provided by the IMU to estimate the acceleration along the gravity vector. Finally, the acceleration signal is low-pass filtered to obtain a gravity measurement. Details about this processing are given in section \ref{part_process}.

\section{Hybridization  with classical accelerometers and gyroscopes}\label{part_hybrid}

\begin{figure*}[t]
\includegraphics[width=0.75\textwidth]{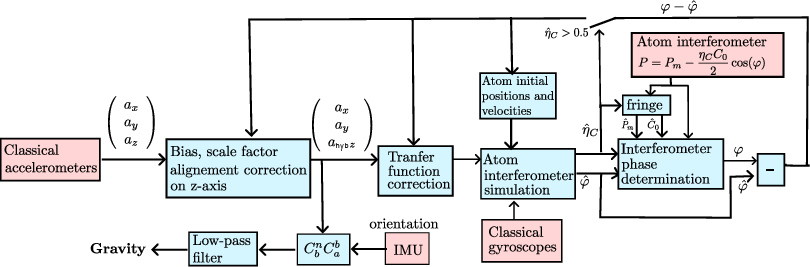}
\caption{\label{fig:hybridation} Hybridization between the atom interferometer and the classical accelerometers and gyroscopes and gravity derivation.}
\end{figure*}

In a strapdown configuration, the onboard gravimeter undergoes rotations, and the free-falling atoms are subjected to Coriolis, centrifugal, and Euler forces that depend on the position and velocity of the atoms. These forces induce a contrast loss and an additional phase shift in the atom interferometer, thereby precluding the use of standard hybridization methods~\cite{Merlet2009,Lautier2014,Bidel2018,Che2025,Kaczmarczuk2026}. Here, we propose a hybridization protocol compatible with rotations, as illustrated by the block diagram of Fig.~\ref{fig:hybridation}. The main idea is to correct the errors of the z-axis classical accelerometer by minimizing the difference between the measured phase of the atom interferometer and its estimation by the classical accelerometers and gyroscopes. This minimization is performed only on measurement cycles in which the contrast of the atom interferometer is sufficiently high. In the following, we describe this protocol in detail.

\subsection{Classical accelerometer modeling}

First, the accelerations are estimated at the theoretical position of the MOT i.e. at the center of MOT coils, which we define as our origin, using the relation:
\begin{equation}
a_j=a_{acc\,j}+(\mathbf{\Omega}\times\mathbf{\Omega}\times\mathbf{r_{acc j}} + \mathbf{\Dot\Omega}\times\mathbf{r_{acc j}})\cdot \mathbf{e_j}
\end{equation}
where $j\in \left\{x,y,z\right\}$, $a_{acc\,j}$ is the measurement of the classical accelerometer measuring along $j$ direction at a position $\mathbf{r_{acc j}}$ relative to the MOT, $\mathbf{\Omega}$, $\mathbf{\dot \Omega}$ are the angular velocity and angular acceleration measured by the gyroscopes and $\mathbf{e_j}$ is the unit vector along $j$ axis. The referential used here is the one linked to the sensor head with the axes defined in Fig. \ref{fig_principle}.

The output of the hybrid accelerometer $\mathbf{a}_{\mathrm{hyb}}$ will be the acceleration vector at the MOT position $\mathbf{a}$ in which the z-component is corrected by the atom interferometer using the relationship :
\begin{equation}
\mathbf{a}_{\mathrm{hyb}}=
\begin{pmatrix}
a_x\\
a_y\\
a_z-\hat b_z-\hat \epsilon_{zz} (a_z+g_0) - \hat \epsilon_{zx}a_x-\hat \epsilon_{zy} a_y\\
\end{pmatrix}
\end{equation}
where $\hat b_z$, $\hat \epsilon_{zz}$, $\hat \epsilon_{zx}$ and $\hat \epsilon_{zy}$ are respectively the bias, scale factor error and alignment errors estimated by the atom interferometer.

\subsection{Atom interferometer phase estimation}\label{part_PhaseEst}

To estimate the phase of the atom interferometer when the atoms are subjected to a time-varying acceleration and rotation, we compute the position $\mathbf{r}$ and the velocity $\mathbf{v}$ of the free-falling atoms by solving numerically Newton's second law $\mathbf{\ddot r}=\mathbf{F}/m$ with the pseudo-inertial force $\mathbf{F}/m=-\mathbf{a}_{\mathrm{hyb}}-2\mathbf{\Omega}\times \mathbf{v}-\mathbf{\Omega}\times\mathbf{\Omega}\times \mathbf{r}-\mathbf{\dot \Omega}\times \mathbf{r}$ using the measurements of the hybrid accelerometer $\mathbf{a}_{\mathrm{hyb}}$ and the measurement of the classical gyroscopes $\mathbf{\Omega}$. For this computation, we also correct the classical acceleration measurements from their transfer function that is modeled by a second order low pass filter : 
\begin{equation}
h_{cl}(\omega)=\frac{1}{1-\frac{\omega^2}{\omega_0^2}+i\frac{\Gamma}{\omega_0^2}\omega}\,e^{-i\,\omega\, t_d}
\end{equation}
where $\omega_0$ is the resonant frequency, $\Gamma$ is the damping and $t_d$ is a delay.

The phase of the atom interferometer is finally estimated by using the estimated position of the atom $\mathbf{\hat r}$ at the time of the three Raman laser pulses :
\begin{equation}
\hat \varphi=\mathbf{k_{\mathrm{eff}}}\cdot\left(\mathbf{\hat r}(t_0+2T)-2\mathbf{\hat r}(t_0+T)+\mathbf{\hat r}(t_0)\right)
\end{equation}

\subsection{Offset $P_m$ and nominal contrast $C_0$ estimation }

It is also necessary to estimate the offset of the fringe $P_m$ and the contrast $C$ (see Eq. \ref{Eq_OutputAI}). $P_m$ is estimated recursively at each cycle using the following formula $\hat P_{m,i+1}=\hat P_{m,i}-G_P (P_i-\hat P_{m,i})$ where $i$ is the cycle index. For the contrast, we separately estimate the contrast in absence of rotation $C_0$ and the contrast reduction factor $\eta_C=C/C_0$ induced by rotation. Like $P_m$, $C_0$ is estimated recursively using the equation $\hat C_{0,i+1}=\hat C_{0,i}+G_C\left((P_i-\hat P_{m,i})^2-\hat \eta_{C,i}^2\, \hat C_{0,i}^2/8-\sigma_P^2\right)$ where $\sigma_P=\num{3e-3}$ is the standard deviation on the measurement noise on the probability transition. The estimation of $C_0$ is only active when the rotation induced contrast loss is small, i.e. $\eta_C> 0.9$.

\subsection{Rotation induced contrast loss}\label{Sec_ContLoss}

The contrast loss induced by rotation arises from the averaging of the interference fringes over the cold-atom ensemble. In this case, the output of the atom interferometer can be expressed as :
\begin{equation}
\begin{split}
P=P_m-\frac{C_0}{2}\int \int \cos (\varphi(\bm{r}_0+\bm{\delta r}_0,\mathbf{v}_0+\bm{\delta v}_0))\\
 f_r(\bm{\delta r_0})f_v(\bm{\delta v_0})\;d\bm{\delta r_0}\; d\bm{\delta v_0}
\end{split} 
\end{equation}
where $\bm{v}_0$ and $\bm{r}_0$ are the mean initial velocity and position, respectively, and $f_{v}$ and $f_r$ are the position and velocity probability distributions of the cold-atom ensemble, which are assumed to be zero-centered and symmetric. By expanding the phase to first order, we obtain:
\begin{equation}
\varphi\approx\varphi(\mathbf{r}_0,\mathbf{v}_0)+\bm{\nabla}_{r_0} \varphi \cdot \bm{\delta r}_0+\bm{\nabla}_{v_0} \varphi \cdot \bm{\delta v}_0
\end{equation}
Substituting this expression into the integral yields:
\begin{equation}
P=P_m-\frac{C_0}{2}\,\eta_C\cos(\varphi(\bm{r}_0,\bm{v}_0)) 
\end{equation}
with:
\begin{equation}
\eta_C=\left|\mathcal{F}_r\left(\bm{\nabla}_{r_0} \varphi\right)\,\mathcal{F}_v\left(\bm{\nabla}_{v_0} \varphi\right)\right|
\end{equation}
where $\mathcal{F}_r$ and $\mathcal{F}_v$ are the Fourier transforms of $f_{r}$ and $f_{v}$, respectively. 

Assuming Gaussian distributions for both the initial positions and velocities, the contrast reduction factor $\eta_C$ simplifies to:
\begin{equation}\label{eq_etaC}
\eta_C=\exp\left(-\frac{1}{2}\sum_{j=x,y,z}\left[\sigma_j^2\left(\frac{\partial\varphi}{\partial j_0}\right)^2+\sigma_{v_j}^2\left(\frac{\partial\varphi}{\partial v_{j0}}\right)^2\right]\right)
\end{equation}
where $\sigma_{j}$ and $\sigma_{v_j}$ are the standard deviations of the initial position and velocity distributions along the $j$ axis, respectively.

The phase derivatives can be evaluated numerically similar to the atom interferometer phase (see \ref{part_PhaseEst}). For small rotation angles ($\left|\mathbf{\Omega}\right|\,T<<1$), an analytical solution can be obtained:
\begin{eqnarray}\label{eq_phase_grad}
\nabla_{r_0} \varphi&=&-T^2\,\mathbf{k_{\mathrm{eff}}}\times \mathbf{A}  \nonumber \\
\nabla_{v_0} \varphi&=&-2T^2\, \mathbf{k_{\mathrm{eff}}}\times \mathbf{\Omega}_{23} +t_0 \nabla_{r_0} \varphi  
\end{eqnarray}
where $\mathbf{A}=(\mathbf{\Omega}_{23}-\mathbf{\Omega}_{12})/T$ is the mean angular acceleration during the atom interferometer sequence, $\mathbf{\Omega}_{12}=\frac{1}{T}\int_{t_0}^{t_0+T}\mathbf{\Omega}(t) dt$ is the mean angular velocity between the first and the second Raman pulses and $\mathbf{\Omega}_{23}=\frac{1}{T}\int_{t_0+T}^{t_0+2T}\mathbf{\Omega}(t) dt$ is the mean angular velocity between the second and the third Raman pulses.

For the contrast loss estimation, we assume that the velocity distribution is isotropic ($\sigma_{vx}=\sigma_{vy}=\sigma_{vz}=\sigma_v$) and that the position distribution is symmetric with respect to the axis of the MOT coils ($\sigma_{y_0}=\sigma_{z_0}$). Under these assumptions and using the analytical solution for small angular velocity (see Eq. \ref{eq_phase_grad}), the contrast reduction factor becomes:
\begin{equation}\label{eq_etaC_ana}
\begin{split}
\eta_C&=\exp\Biggl(-\frac{k_{\mathrm{eff}}^2T^4}{2}\Bigl(\sigma_{x_0}^2 A_y^2+\sigma_{y_0}^2 A_x^2\\
\quad & +\sigma_v^2\left((2\Omega_{23x}+A_x t_0)^2+(2\Omega_{23y}+A_y t_0)^2\right)\Bigl)\Biggl)
\end{split}
\end{equation}
For the airborne and marine motions considered in this work (see Sec. \ref{section_dynamic}), the analytical formula yields results that are in close agreement with the numerical calculations. Nonetheless, a small but non-negligible discrepancy remains. We therefore rely on the numerical simulation for the quantitative results presented in this paper. However, the analytical solution provides valuable physical insight into the dependence of the contrast loss on the experimental parameters.

\subsection{Correction of the classical accelerometer}\label{part_CorrClassAcc}

Finally, the phase of the atom interferometer $\varphi$ is determined using the estimated phase from the classical inertial sensors $\hat\varphi$ to lift the ambiguity of the cosine function and using the estimated parameters $\hat P_m$, $\hat C_0$ and $\hat \eta_C$. The correction parameters of the classical accelerometer ($b_z, \epsilon_{zz}, \epsilon_{zx},\epsilon_{zy},\Gamma, \omega_0, t_d$), as well as, the parameters of the cold atom ensemble ($x_0,y_0,v_{0x},v_{0y},\sigma_v, \sigma_x, \sigma_y$) could be estimated continuously by minimizing $\Delta\varphi=\varphi-\hat \varphi$, the difference between the phase of the interferometer and its estimation, as shown in \cite{Kaczmarczuk2026}. For the analysis performed here, we estimate continuously only the accelerometer bias using the relation $\hat b_{z,j+1}=\hat b_{z,j}-G_b \frac{\Delta\varphi}{k_{\mathrm{eff}}T^2}$. The other parameters are supposed to be constant over the one-hour long duration of a run and their values are determined by minimizing $\Delta\varphi_{rms}$, the RMS value $\Delta\varphi$ calculated over the run. Also, we ignore cycles in which the estimated contrast reduction factor is below 0.5 ($\eta_C<0.5$). 

The estimated parameters obtained in the different testing conditions are shown in Table \ref{table_param}. The parameters obtained for the cold atom ensemble are quite consistent with expectations. We can point out that the standard deviation of the velocity distribution extracted from this minimization is in agreement with the one obtained by Raman spectroscopy ($\sigma_v=11.9$ mm/s). The parameters of the classical accelerometer and their variations are also in agreement with the datasheet of the sensor, except for frequency of resonance of the classical accelerometer ($\omega_0$) that exhibit large variations from one run to another, which differ by the level of vibrations and/or the interferometer duration. This could be explained by erroneous modeling of the classical accelerometer transfer function.

\begin{table}[h]
\caption{\label{table_param} Estimated parameters through the minimization of $\Delta\varphi_{rms}$ for four different experimental runs. For each experimental run the gravimeter was submitted to airborne and marine motion (see Fig. \ref{fig_g_motion}). Each runs were taken in different configurations : $T=$ 20 or 10 ms and with or without vibration isolation platform. The error bars correspond to the parameter variations leading to a $\Delta\varphi_{rms}$ increase of 1 mrad.}
\begin{ruledtabular}
\footnotesize
\begin{tabular}{lrrrrr}
\textbf{Runs}               &\multicolumn{1}{c}{\textbf{1}}&\multicolumn{1}{c}{\textbf{2}}&\multicolumn{1}{c}{\textbf{3}}&\multicolumn{1}{c}{\textbf{4}}\\
Vib.     plat.              &\multicolumn{1}{c}{yes}       &\multicolumn{1}{c}{yes}       &\multicolumn{1}{c}{no}        &\multicolumn{1}{c}{no}\\
T                           &\multicolumn{1}{c}{20 ms}     &\multicolumn{1}{c}{10 ms}     &\multicolumn{1}{c}{20 ms}     &\multicolumn{1}{c}{10 ms}\\
\colrule

$x_0$(mm)                                 & $0.14 \pm 0.02$     & $0.15 \pm 0.01$   & $0.12  \pm 0.03$    & $0.21  \pm 0.02$\\
$y_0$(mm)                                 & $0.54 \pm 0.03$     & $0.57 \pm 0.01$   & $0.65  \pm 0.03$    & $0.92  \pm 0.02$\\
$v_{x_0}$(mm/s)                           &-$1.85\pm 0.34$      &-$1.16 \pm 0.08$   &-$1.38  \pm 0.27 $   &-$1.02  \pm 0.12$ \\
$v_{y_0}$(mm/s)                           & $0.55 \pm 0.36$     & $0.53 \pm 0.08$   & $0.58  \pm 0.27 $   & $0.55  \pm 0.11$ \\
$\sigma_{x_0}$(mm)                        & $0.54 \pm 0.02$     & $0.44 \pm 0.02$   & $0.44  \pm 0.04 $   & $0.45  \pm 0.04$ \\
$\sigma_{y_0}$(mm)                        & $1.19 \pm 0.03$     & $1.14 \pm 0.01$   & $1.11  \pm 0.02$    & $1.14  \pm 0.02$ \\
$\sigma_{v}$(mm)                          & $12.07 \pm 0.18$    & $11.73\pm 0.44$   & $11.36 \pm 0.13$    & $11.56 \pm 0.06$  \\
\colrule   
$t_d$($\mu$s)                             & $82.8 \pm 0.9\,\ $  & $83.8\pm 0.6\,\ $ & $79.6  \pm 0.4\,\ $ & $80.9  \pm 0.2\,\ $ \\
$\Gamma/\omega_0^2$($\mu$s)               & $93.2 \pm 0.9\,\ $  & $93.1\pm 0.6\,\ $ & $96.2  \pm 0.4\,\ $ & $100.5 \pm 0.2\,\ $ \\
$\omega_0^{\text{-}2}$($10^{\text{-}8}$s²)& $1.77 \pm 0.83$     & $2.16\pm 0.42  $  & $4.39  \pm 0.11$    & $3.09  \pm 0.04$\\
$\epsilon_{zz}\cdot 10^{\text{-}6}$       & -$506 \pm 25\,\ \ $ &-$417\pm 14\ \ $   &-$390   \pm 16\ \  $ &-$625   \pm 17\ \ $\\
$\epsilon_{zx}\cdot 10^{\text{-}6}$       & $334  \pm 14\,\ \ $ & $327\pm 6\quad\,$ & $357   \pm 12\ \  $ & $367   \pm 8\quad\,$\\
$\epsilon_{zy}\cdot 10^{\text{-}6}$       & -$498 \pm 16\,\ \ $ &-$508\pm 7\quad\,$ &-$519   \pm 13\ \  $ &-$501   \pm 9\quad\,$
\end{tabular}
\end{ruledtabular}
\end{table}

The RMS values of the phase difference $\Delta\varphi_{rms}$ obtained in different conditions are shown in Table \ref{tab_diff}. We observe that its increase in dynamic conditions, which could arise from imperfect modeling of the additional rotations and accelerations and amplitude-modulation noise \cite{Wang2026_2}. However, the phase difference remains sufficiently small to lift the fringe ambiguity ($\Delta\varphi_{rms}\ll \pi$). We observe also that the vibration isolation platform leads to better phase estimation which means that the high frequency part of accelerations and (or) rotations are not sufficiently well modeled. We observe also a significant drop of contrast for airborne and marine motions. As expected from Eq. \ref{eq_etaC}, the drop of contrast is more pronounced for $T$=20 ms than $T$=10 ms.

\begin{table}[h]
\caption{Rms value $\Delta\varphi_{rms}$ of the difference between the phase of the interferometer and its estimation for different conditions. The column $\eta_C>0.5$ indicates the proportion of measurements for which $\eta_C>0.5$. $\Delta\varphi_{rms}$ is computed only for cycles in which $\eta_C>0.5$.\label{tab_diff}}
\begin{ruledtabular}
\begin{tabular}{lccccc}
\textrm{Condition}& vib. &T   & $\eta_C>0.5$ &$\Delta\varphi_{rms}$ & $\frac{\Delta\varphi_{rms}}{k_{\mathrm{eff}}T^2}$\\
									& plat.&(ms)&              &(rad)                 & (mGal)  \\
\colrule
         & no  & 20  & 100\% & 0.072 & 1.12 \\
				 & yes & 20  & 100\% & 0.072 & 1.12\\
Static   & no  & 10  & 100\% & 0.058 & 3.57\\
         & yes & 10  & 100\% & 0.056 & 3.50\\
\colrule
         & no  & 20  & 67.6\%  &0.315 &4.89\\
				 & yes & 20  & 16.4\%  &0.152 &2.35\\
Airborne & no  & 10  & 99.6\%  &0.246 &15.28\\
         & yes & 10  & 90.9\%  &0.121 &7.50\\
\colrule
         & no  & 20  & 2.1\%  &0.369 &5.73\\
Marine   & yes & 20  & 1.1\%  &0.119 &1.85\\
         & no & 10   & 45.7\% &0.268 &16.64\\
         & yes & 10  & 38.9\% &0.113 &7.02\\
\end{tabular}
\end{ruledtabular}
\end{table}

\section{Gravity derivation from accelerometer and attitude measurements}\label{part_process}

In this section, we present how gravity is derived from accelerometer and attitude measurements. Unlike the gyro-stabilized gravimeter, for which only a single-axis acceleration measurement is required, the strapdown gravimeter requires a three-axis acceleration measurement. Here, the classical accelerometer aligned with the z-axis (vertical) is corrected by the atom interferometer, whereas the two remaining axes are measured by uncorrected classical accelerometers. The acceleration obtained here is in the accelerometer frame (a). To obtain gravity, we first transform to the IMU frame (b), where the roll, pitch, and yaw angles are available, and then to the navigation frame (n), i.e. the local north, east and down directions, using the roll, pitch, and yaw angles provided by the IMU:
\begin{equation}
a^n=C^n_{b} C^{b}_{a} a^a
\end{equation}
where $C^n_b=R_z(-\alpha)R_y(-\chi)R_x(-\eta)$, $R_i$ is the rotation matrix about the axis $i$, and $\eta$, $\chi$, $\alpha$ are, respectively, the roll, pitch, and yaw angles. Estimation of the accelerometer to IMU frame transformation matrix, $C^{b}_{a}$, is described in Sec.\ref{section_static_orientations}, while the IMU to navigation frame transformation matrix, $C^n_{b}$, is obtained by integration of angular rates observed by the IMU, corrected for the Earth rotation rate. The roll and pitch angles are initialized based on leveling, using the two horizontal accelerometers, while the yaw angle is initialized based on direct gyrocompassing using gyroscopes \cite{Groves2013}.

For tests on a motion simulator, gravity is obtained by low-pass filtering the downward component of the acceleration in the navigation frame, $a^n_z$. In this case, we use a Gaussian filter with a Full-Width-Half-Maximum (FWHM) of 50 s, which has been shown to be optimal for an airborne survey \cite{Bidel2023}. On a real moving platform, measurements would also have to be corrected for kinematic and Eötvös accelerations, which are here assumed to average out in time \cite{Bidel2023}.

With this method, the gravity measurement error in the small roll and pitch angles approximation can be written:
\begin{equation}\label{eq_err_g}
\delta g=\delta a_z-\delta\chi a_x +\delta\eta a_y-\chi \delta a_x +\eta\delta a_y
\end{equation}
where $\delta\chi$ and $\delta\eta$ are the roll and pitch angles errors, and $\delta a_{x,y,z}$ are the acceleration errors. Compared to the gyro-stabilized gravimeter, a strapdown instrument introduces additional error terms $-\chi \delta a_x +\eta\delta a_y$, which depend on the x and y accelerometer errors and on the roll and pitch angles. Although the impact of these errors is smaller than that of the z accelerometer error, the uncorrected errors (datasheet: \num{4E-2} \unit{\meter\per\second\squared}) are too large to allow precise gravity measurements at large tilt angles. The x and y accelerometers are therefore calibrated by measuring gravity at different instrument tilts (see Sec. \ref{section_static_orientations}). Once calibrated, their repeatability over one year is below \num{2E-3} \unit{\meter\per\second\squared} (datasheet).

\section{Static tests}

\subsection{Gravimeter vertically aligned}

\begin{figure}[htbp]
\textbf{A} : Allan deviation $T$=20ms
\includegraphics[width=0.42\textwidth]{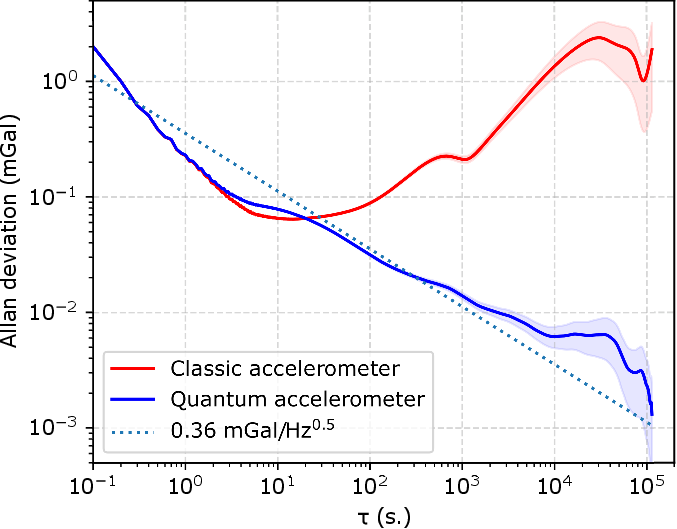}
\vspace{5mm}

\textbf{B} : Allan deviation $T$=10ms
\includegraphics[width=0.42\textwidth]{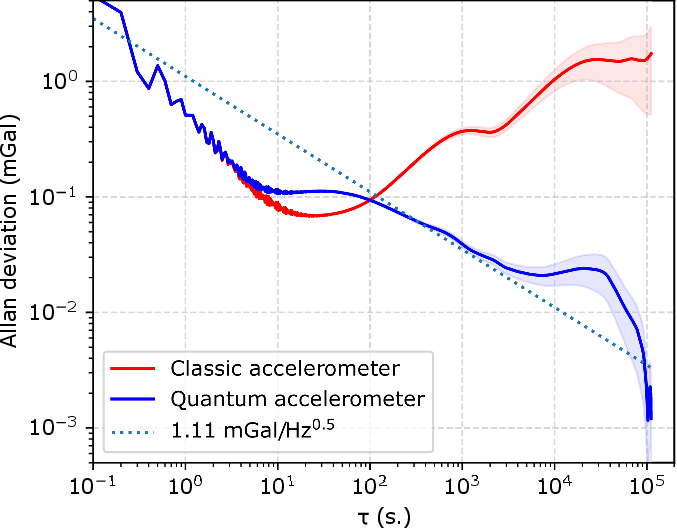}
\vspace{5mm}

\textbf{C} : Gravity measurements over 18 days
\includegraphics[width=0.42\textwidth]{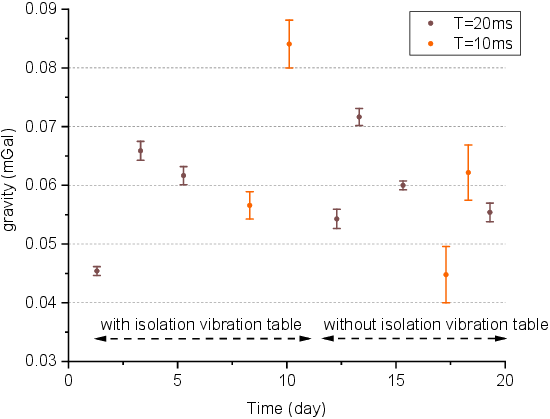}
\caption{\label{fig_g_static}Gravity measurements in static conditions with the gravimeter vertically aligned. \textbf{A},\textbf{B}: Allan deviation of the 63 hours gravity measurements for $T$=20 ms and $T$=10 ms. \textbf{C}: gravity measurements over 18 days. The gravity values are offset by 980 885 mGal. The measurements for $T$=10 ms have been corrected by -2.19 mGal to take into account the systematic difference between $T$=20 ms and $T$=10 ms. The acquisition durations for each point are between 14 h and 63 h. The error bars, given at 1$\sigma$, were estimated assuming a white-noise amplitude of 1.11 \unit{mGal.Hz^{-0.5}} for $T$=10 ms and 0.36 \unit{mGal.Hz^{-0.5}} for $T$=20 ms.}
\end{figure}

The gravimeter was first tested in a vertical alignment under static conditions for $T$=20 ms and $T$=10 ms. The Allan deviation of the 63 hours gravity measurements is shown in Fig. \ref{fig_g_static}. We clearly observe that the atom interferometer corrects the drift of the classical accelerometer for time scales larger than 30 s for $T$=20 ms and 100 s for $T$=10 ms. In the long term ($10^4$ s), the Allan deviation drops below 0.01 mGal for $T$=20 ms and below 0.04 mGal for T=10 ms. We obtain better stability measurements for T=20 ms, as expected, since the scale factor is four times larger. However, T=10 ms suffers less from rotation-induced contrast losses (see Eq. \ref{eq_etaC_ana})  and may be better suited for dynamic measurements. We also compared the Allan deviations obtained with and without the vibration isolation platform, and did not observe any significant difference, indicating that under static conditions the stability is not limited by ground vibrations in the laboratory. It is also relevant to apply the low-pass filter used for airborne gravity campaigns, i.e., a Gaussian with a FWHM of 50 s. We obtained for the gravity measurements a standard deviation of 0.04 mGal for $T$=20 ms and 0.13 mGal for $T$=10 ms.

Over a period of 18 days, gravity was regularly measured in static conditions with the gravimeter vertically aligned (see Fig.\ \ref{fig_g_static}). During that period, the gravimeter was subjected to different motions imposed by the hexapod, while the vibration isolation platform was removed halfway through the period. The gravity measurements remain within a range of 0.025 mGal for $T$=20 ms and 0.033 mGal for $T$=10 ms, confirming the excellent long-term stability of the gravimeter.

\subsection{Gravimeter tilted}\label{section_static_orientations}

In this section, gravity measurements are reported under static conditions for various orientations up to 17\unit{\degree} tilt angle. These measurements enabled the calibration of the x- and y-axis classical accelerometers and provided an assessment of the instrument's capability to measure gravity when it is not aligned with the gravity vector.

The errors of the x- and y-axis classical accelerometers,  $\delta a_{x(y)}$, are modeled by the following equations:
\begin{align}\label{Eq_err_axy}
\delta a_x&=b_x+\epsilon_{xx} a_x +\epsilon_{xy} a_y + \epsilon_{xz} (a_z+g_0) \nonumber\\
\delta a_y&=b_y+\epsilon_{yy} a_y + \epsilon_{yz} (a_z+g_0)
\end{align}

In the static case, gravity can be estimated independently of the orientation using the norm of the acceleration vector, $g=\sqrt{a_x^2+a_y^2+a_z^2}$. The biases ($b_x$,$b_y$), scale factor errors ($\epsilon_{xx}$,$\epsilon_{yy}$), and alignment errors ($\epsilon_{xy},\epsilon_{xz},\epsilon_{yz}$) are estimated by fitting the error on the gravity estimated from the norm of the uncorrected acceleration ($a_x,a_y,a_{\mathrm{hyb}\,z}$) to the following equation:
\begin{equation}
\delta g = \sqrt{g^2+ \sum_{i=x,y} 2 \delta a_i (a_i-\delta a_i)+\delta a_i^2}-g 
\end{equation}

This method enables the determination of the bias with an uncertainty of \num{3e-5} \unit{\meter\per\second\squared}, the scale factor with an uncertainty of \num{1e-6}, and the alignment errors with an uncertainty of \num{1E-5}. These uncertainties are significantly smaller than the long-term stability specifications from the datasheet, which are equal to \num{1E-3} \unit{\meter\per\second\squared} for the bias, and \num{1E-4} for the scale factors and alignment errors.

The orientation of the accelerometer frame ($a$) with respect to the IMU reference frame ($b$), given by the transformation matrix $C^{a}_{b}$, is estimated by fitting the measured acceleration ($a_x-\delta a_x,a_y-\delta a_y,a_{\mathrm{hyb}\,z}$) to the gravity vector in the accelerometer frame,  $C^{a}_{b}C^{b}_{n} g^n$. This method yields the determination of the accelerometer frame orientation with an uncertainty of 4 $\mu$rad.

\begin{figure}[h]
\includegraphics[width=0.49\textwidth]{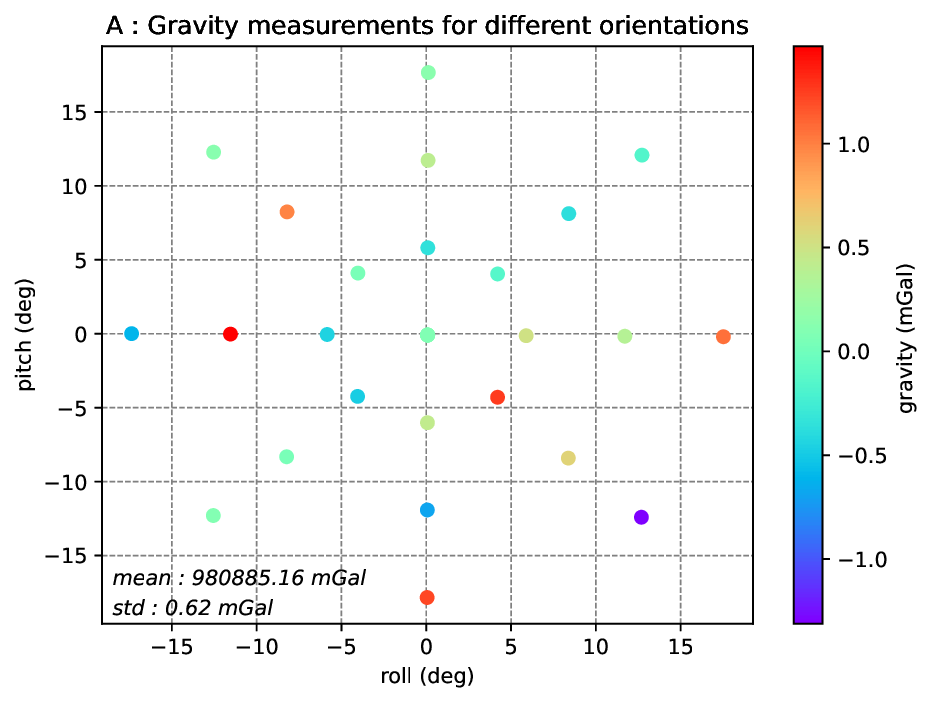}
\includegraphics[width=0.47\textwidth]{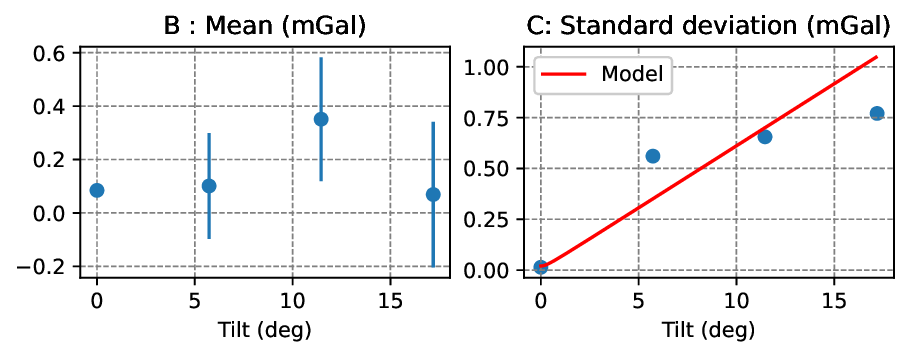}
\caption{\label{fig_parabola}Gravity measurements under static conditions for different orientations of the sensor (T=20 ms). The gravity values are offset by 980 885 mGal. A : Gravity measurements for various roll and pitch angles. B,C : Mean values and standard deviations of the gravity measurements as a function of the tilt angle of the gravimeter. These values were computed with 6 measurements for zero tilt and 8 measurements for others tilts. The model for the standard deviations (red line) assumes a standard deviation of 3.5 mGal for the x- and y-axis accelerometer measurements and 0.05 mGal for the z-axis accelerometer measurements.}
\end{figure}

The measurements of gravity obtained with these calibrations are shown in Fig. \ref{fig_parabola}. For each of the 25 orientations, the gravity was measured over 600 s. The mean value of gravity agrees within 0.1 mGal with the value obtained when the instrument is aligned with the gravity vector. The standard deviation of the measurements is 0.62 mGal. The bottom-right inset of Fig. \ref{fig_parabola} shows that this standard deviation increases with the tilt angle, which may be attributed to an error on the horizontal accelerometers of approximately 3.5 mGal, consistent with the observed long-term stability of the accelerometers. Part of the tilt-dependent increase in errors may also be attributed to systematic effects linked to the tilt of the gravimeter \cite{Templier2022}, such as wavefront aberrations \cite{Schkolnik2015} or light shifts \cite{Gauguet2008}. Investigations of these effects, which are beyond the scope of this article, should be conducted in future work to assess the tilt-dependent accuracy of the atom accelerometer.

\subsection{Dynamic tests}\label{section_dynamic}

\begin{figure}[htbp]
A Motions programmed on the hexapod
\includegraphics[width=0.47\textwidth]{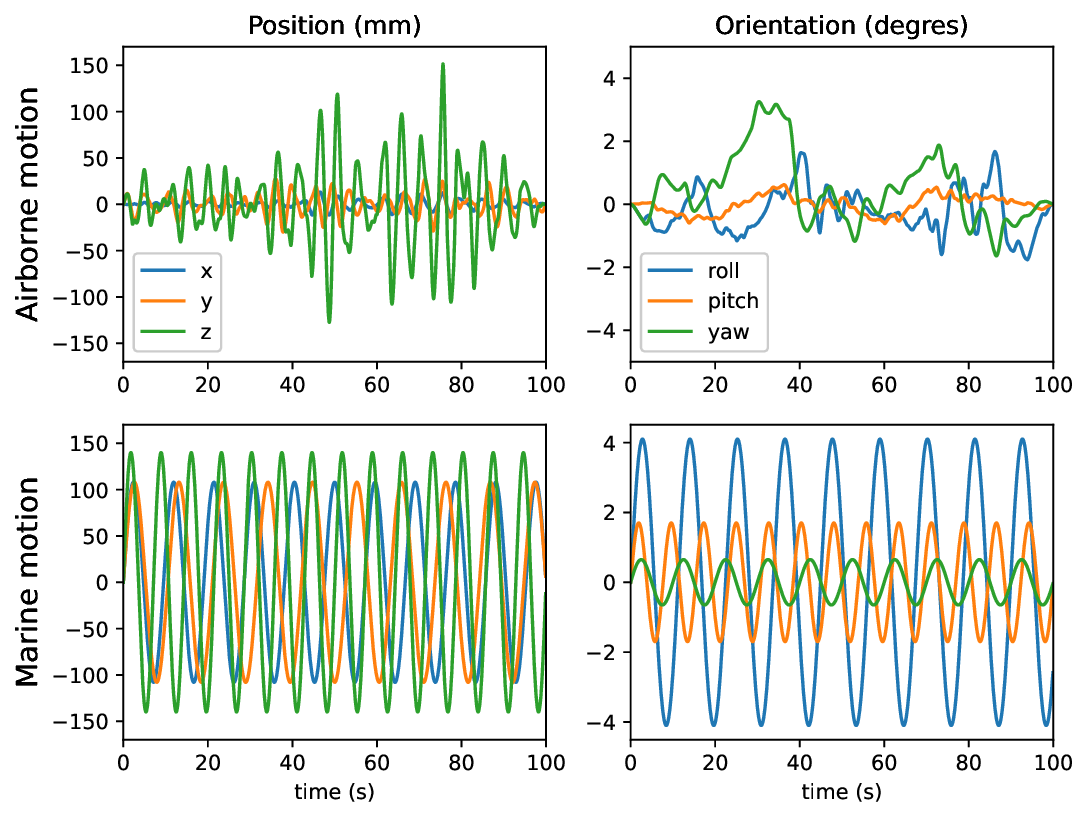}
\vspace{5mm}

B Accelerations and rotations during airborne motion
\includegraphics[width=0.47\textwidth]{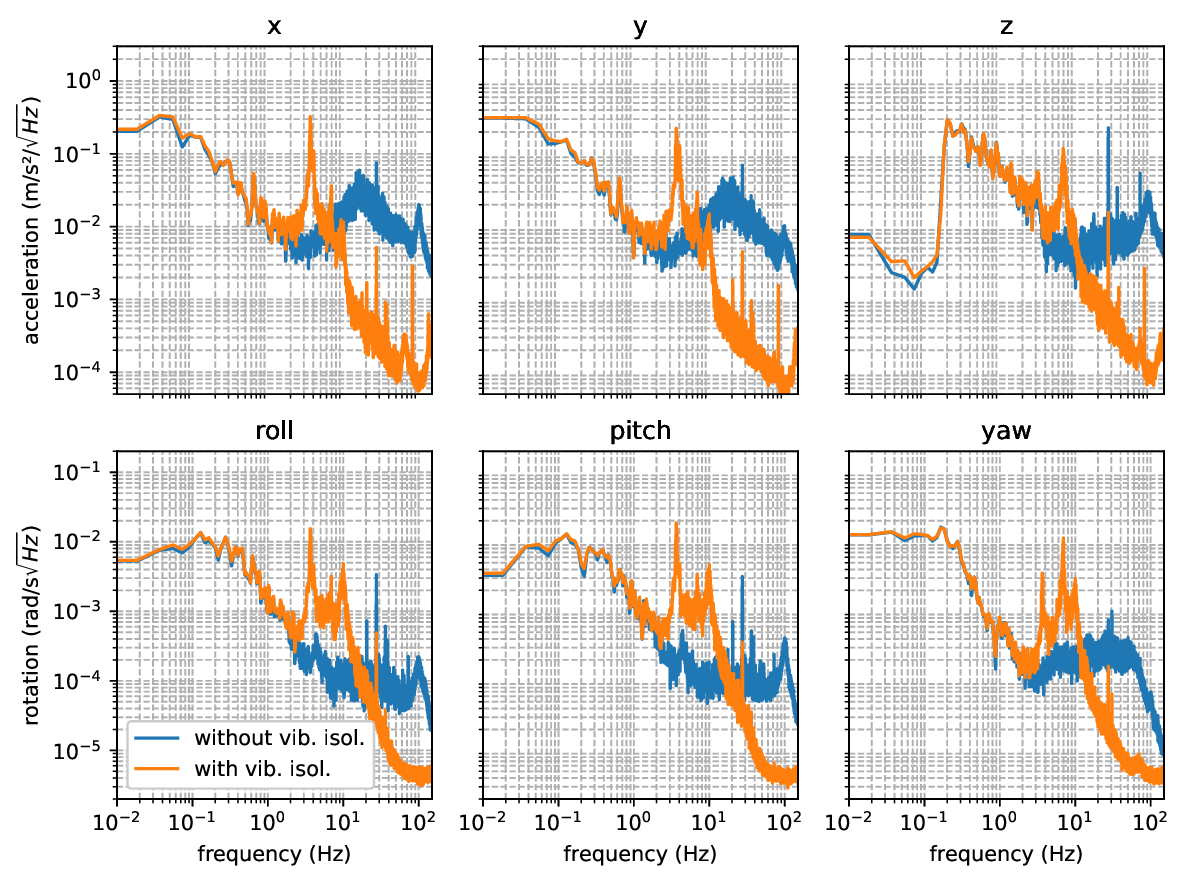}
\vspace{5mm}

C Accelerations and rotations during marine motion
\includegraphics[width=0.47\textwidth]{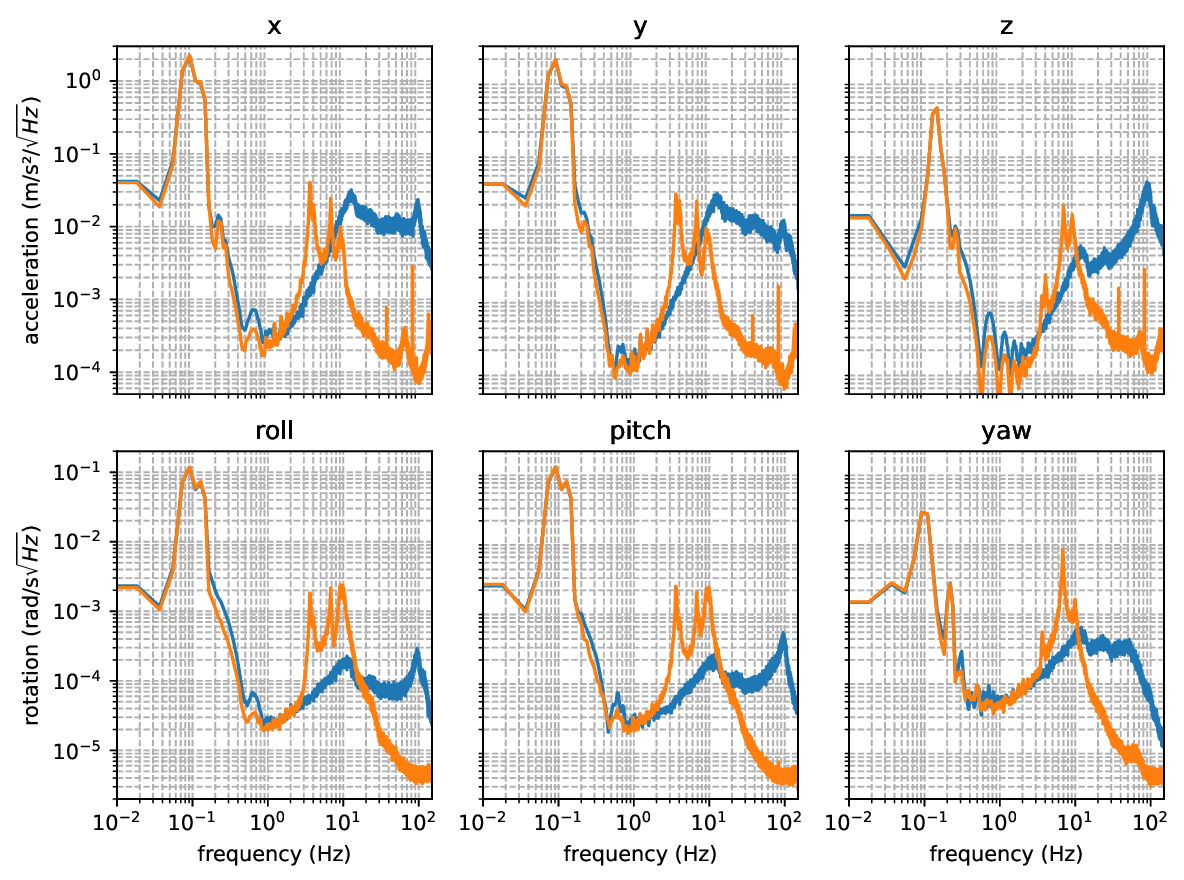}
\caption{\label{fig_AccRot_plane_boat} A : Airborne and marine motions programmed on the hexapod. B,C : Accelerations and rotations measured by the classical accelerometers and gyroscopes in the sensor head during airborne (B) and marine motion (C). Blue: without vibration isolation platform, red : with vibration isolation platform}
\end{figure}

The cold atom gravimeter was tested using a motion simulator to reproduce airborne and marine motions as faithfully as possible. For airborne motion, we used 100 s of IMU data from a DTU flight campaign in Antarctica with a Twin-Otter fixed-wing aircraft (nonturbulent part), as described in \cite{Bidel2020}. The motion simulator was programmed to reproduce translational and rotational motion measured by the IMU during flight. To comply with motion restrictions of the hexapod, the data was subjected to high-pass filtering. For marine motion, we applied sinusoidal motion with the mean frequency and amplitude of an 80 m boat in the North Atlantic Ocean. The translational amplitudes were also reduced to fit the range of the hexapod ($\pm$180 mm). The motions programmed for the hexapod are shown in Fig. \ref{fig_AccRot_plane_boat}.

While the hexapod executed the simulated airborne motion, we recorded the accelerations and angular velocities measured by the classical sensors inside the sensor head, with and without the vibration isolation platform. The results are shown in Fig. \ref{fig_AccRot_plane_boat}. In addition to the programmed motion, we also observed high-frequency accelerations originating from vibrations of the hexapod actuators. We observed that the vibration isolation platform effectively attenuates high-frequency accelerations above 10 Hz and angular velocities above 20 Hz but amplifies accelerations and angular velocities near the platform resonances ranging from 2.5 to 10 Hz.

The gravimeter was successively subjected to 1000 s of airborne motion, 1000 s of static conditions, 1000 s of marine motion, and finally a static phase. We compared four different configurations: with or without the isolation platform and T = 20 or 10 ms. The vibration isolation platform allows a better estimation of the phase of the atom interferometer by attenuating high-frequency motion that is not well modeled; however, it increases the rotation level due to its resonances and thus decreases the contrast. An interrogation time $T$ = 20 ms provides lower noise on the atom accelerometer than $T$ = 10 ms (see Fig. \ref{fig_g_static}), but the contrast loss due to rotation is greater (see Eq. \ref{eq_etaC_ana}).

\begin{figure}[htbp]
\includegraphics[width=0.5\textwidth]{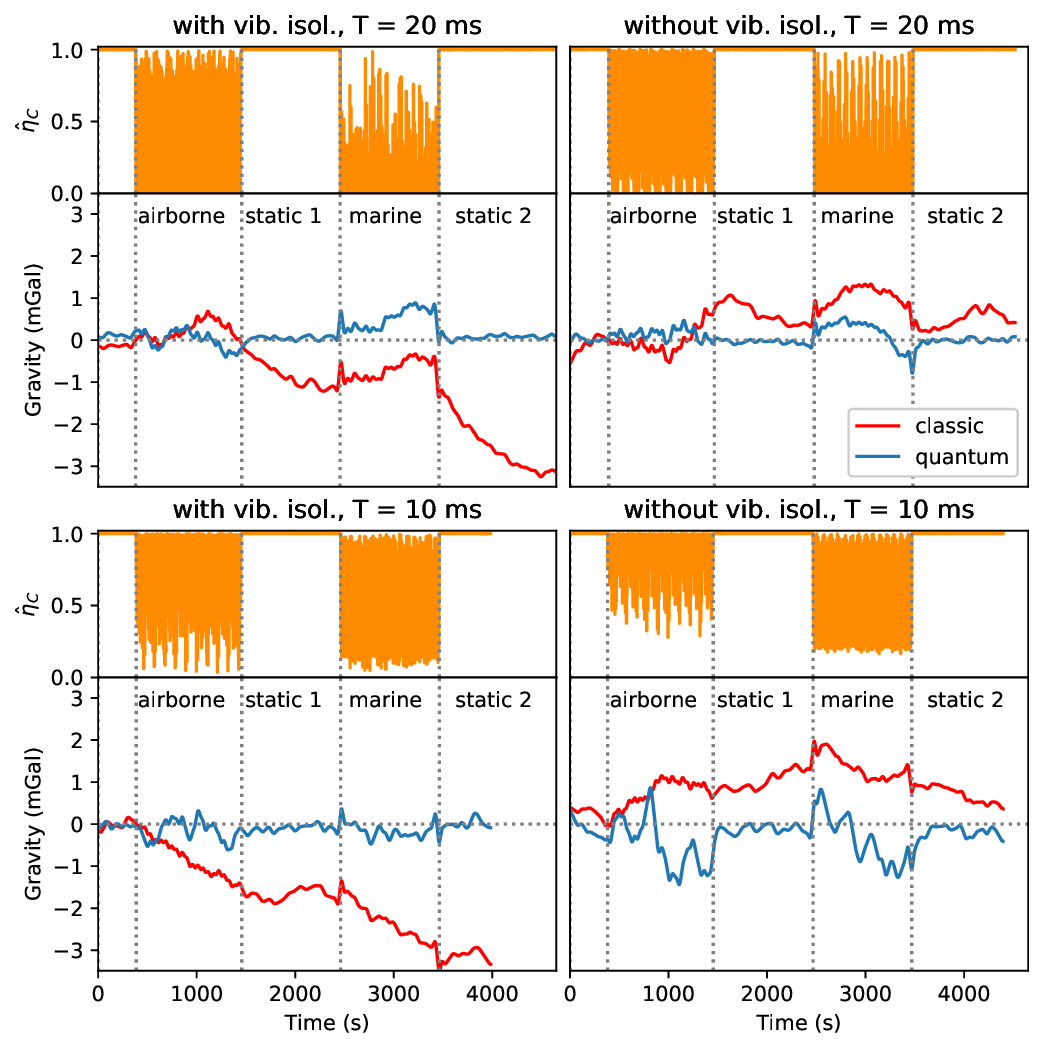}
\caption{\label{fig_g_motion} Gravity measurements during simulated airborne and marine motions for four different configurations: with or without vibration isolation and $T$=20 or 10 ms. The gravity measurements obtained with the quantum accelerometer are offset by 980 885 mGal. The gravity measurements obtained with only the classical accelerometers are offset to start at zero at the beginning of the measurements. $\hat \eta_C$ is the estimated contrast reduction factor see Sec. \ref{Sec_ContLoss}.}
\end{figure}

The results of the gravity measurements are shown in Fig. \ref{fig_g_motion}, and the mean values and standard deviations are given in Table \ref{tab_g_motion}. In the dynamic case, the standard deviation and the mean error remain below 0.6 mGal regardless of the configuration and the type of motion. The comparison with gravity measurements obtained with the accelerometers not corrected by the atom interferometer shows that the accelerometer drift is corrected by the atom interferometer. We observe for marine motion an offset that can reach up to 0.4 mGal between corrected and uncorrected gravity measurements. This offset could be explained by an error in the scale factor of the x- and y-axis accelerometers, which induces an offset proportional to the mean square of the acceleration (see Eq. \ref{eq_err_g} and \ref{Eq_err_axy}):  $\epsilon_{xx(yy)}\left\langle a_{x(y)}^2 \right\rangle/g$ . For marine motion, a scale factor error of \num{1.5E-4} compatible with the drift of the accelerometers induces the shift of 0.4 mGal.

For airborne motion, the best configuration is without the platform and $T$ = 20 ms, leading to measurements with a standard deviation of 0.12 mGal, a mean error of 0.08 mGal, and an RMS error of 0.14 mGal. For marine motion, the best configuration is with the platform and $T$ = 10 ms, leading to a standard deviation of 0.16 mGal, a mean error of -0.22 mGal, and an RMS error of 0.33 mGal. Compared to the results obtained with a gyro-stabilized gravimeter under the same conditions \cite{Bidel2020}, the error is the same for marine motion and reduced by a factor of 2 for airborne motion. For the two motions, the best configuration results in a trade-off between the rotation-induced contrast reduction $\eta_C$ and the error on the estimated atom acceleration $\Delta\varphi/k_{\mathrm{eff}}T^2$ (see Table \ref{tab_diff}).
\begin{table}[h]
\caption{Mean error and standard deviation of gravity measurements obtained during airborne and marine motion simulations and under static conditions.\label{tab_g_motion}.}
\begin{ruledtabular}
\begin{tabular}{ll|cc|cc|cc|cc|}
		  &       &\multicolumn{2}{c|}{Airborne}&\multicolumn{2}{c|}{Static 1}&\multicolumn{2}{c|}{Marine}&\multicolumn{2}{c|}{Static 2}\\
Plat.	&  T    & mean  & std                 & mean  &	std                 & mean & std                & mean & std   \\
\colrule
  no  & 20    & 0.08  & 0.12                & -0.10 & 0.04                &  0.13 & 0.30              & -0.07 & 0.05 \\
 yes  & 20    & -0.05 & 0.21                & -0.01 & 0.04                &  0.44 & 0.24              &  0.01 & 0.04 \\
  no  & 10    & -0.56 & 0.58                & -0.18 & 0.09                & -0.44 & 0.59              & -0.24 & 0.11 \\
 yes  & 10    & -0.22 & 0.24                & -0.16 & 0.07                & -0.22 & 0.16              & -0.04 & 0.10 
\end{tabular}
\end{ruledtabular}
\end{table}

\section{Conclusion}

We demonstrated gravity measurements using a strapdown sensor based on atom interferometry, subjected to airborne and marine motions reproduced by a hexapod platform. To this end, a triad of classical accelerometers was employed, with the z-axis accelerometer (vertical) calibrated and its drift corrected by the atom interferometer. Despite the additional phase shifts and significant contrast losses induced by rotations of the atom interferometer, we obtained promising results, yielding an RMS error of 0.14 mGal for the airborne motion and 0.33 mGal for the marine motion. We also demonstrated static gravity measurements under tilts of up to 17\unit{\degree}, with errors remaining below 1.3 mGal in all cases.

These results were achieved through an algorithm that combines the atom interferometer measurements with those of three classical accelerometers and gyroscopes to correct the bias, scale factor, and alignment errors of the z-axis accelerometer. This algorithm is based on the minimization of the difference between the atom interferometer phase and its estimation from the classical inertial sensors. The algorithm enables also the estimation of the position, size, velocity, and velocity dispersion of the cold-atom ensemble. For long term onboard measurements, this algorithm could be improved in the future by tracking dynamically the variation of all the correction parameters of the classical accelerometers and the parameters of the cold-atom ensemble \cite{Kaczmarczuk2026}.

These results open the way to airborne and shipborne gravimetry with a quantum sensor that does not require a large and complex gyro-stabilized platform, thus enabling the use of smaller carriers such as unmanned aerial or marine vehicles. We also show that at large tilt angles, the accuracy of gravity measurements is limited by the errors on the x- and y-axis classical accelerometers, which are not corrected by the atom interferometer. This limitation could be addressed in future work by using a multi-axes atom interferometer to calibrate all three accelerometers \cite{Templier2022,LeDesma2025,Stolzenberg2025}. Such a three-axis quantum accelerometer would also open the way to vector gravimetry, in which both the amplitude and direction of the gravity vector are measured \cite{Jekeli1994}. Finally, the results reported in this manuscript pave the way toward an Inertial Measurement Unit (IMU) in which the accelerometers and gyroscopes are calibrated and corrected for drift by a cold-atom interferometer, leading to improved navigation precision \cite{Tennstedt2023}.

\begin{acknowledgments}
The authors thank Philippe Martin and Pierre Rouchon for fruitful discussions. This project has received funding from the European Defence Fund (EDF) under grant agreement 101103417 EDF-2021-DIS-RDIS-ADEQUADE. Funded by the European Union. Views and opinions expressed are however those of the author(s) only and do not necessarily reflect those of the European Union or the European Commission. Neither the European Union nor the granting authority can be held responsible for them.
\end{acknowledgments}


\bibliography{biblio}

\end{document}